%% file: 121226-IVB_paper.tex
\documentclass[11pt]{article}

\usepackage[margin=0.82in]{geometry}
\usepackage{amsmath,amssymb,mathtools}
\usepackage{amsthm}
\usepackage{booktabs}
\usepackage{xcolor}
\usepackage{graphicx}
\usepackage{setspace}
\usepackage{microtype}
\usepackage{natbib}
\usepackage[hidelinks]{hyperref}
\hypersetup{
  pdftitle={Diagnosing Included Variable Bias in Models with Mismeasured Confounders},
  pdfauthor={Yingyao Hu and Matthew Shum}
}
\usepackage{enumitem}
\usepackage[font=small,labelfont=bf]{caption}

\setlist{nosep,leftmargin=*}
\newtheorem{proposition}{Proposition}
\newtheorem{corollary}{Corollary}
\newtheorem{lemma}{Lemma}
\newtheorem{theorem}{Theorem}
\theoremstyle{remark}

\theoremstyle{definition}
\newtheorem{assumption}{Assumption}
\newcommand{\E}{\mathbb{E}}
\newcommand{\Prb}{\mathbb{P}}
\newcommand{\Cov}{\operatorname{Cov}}
\newcommand{\Var}{\operatorname{Var}}

\title{Diagnosing Included Variable Bias from Mismeasured Confounders}
\author{Yingyao Hu\thanks{Johns Hopkins University.} \and Matthew Shum\thanks{Caltech and Amazon.}}
\date{}

\begin{document}
\maketitle
\vspace{-1.5em}

\begin{abstract}
We study regressions with a binary confounder proxied by a binary classifier prediction. Omitting the proxy leaves omitted variable bias; including it can introduce included variable bias. If the proxy error is uncorrelated with treatment and the proxy is informative, inclusion does not increase bias or change its sign. If the error is correlated with treatment, inclusion bias can have the opposite sign and be larger. We propose a test of this correlation that requires no validation data. With binary treatment and three proxies, eigendecomposition within treatment cells identifies error rates. Simulations show good size and power.
\end{abstract}

\section{Introduction}
Researchers increasingly use ML classifiers or large language models to proxy for unobserved confounders, such as gender, and control for the predicted proxy in regressions. Controlling for the proxy is not always an improvement over omitting it: when the proxy's measurement error is correlated with treatment, inclusion can increase the bias in the treatment coefficient and even reverse its sign. Because the sign and magnitude of the estimate can therefore depend on which proxy is used, a researcher who tries several proxies may, intentionally or not, select the specification that gives the preferred answer. A principled diagnostic for when a proxy is safe to include is needed.

Consider the multivariable regression
\begin{equation}\label{eq:model}
Y=\alpha X+\gamma Z^*+\varepsilon,
\end{equation}
where $X$ is the treatment of interest and the binary variable $Z^*$ is a confounder: it affects $Y$ and is correlated with $X$. The analyst observes a binary proxy $Z$ in place of $Z^*$.
%

Omitting it leaves $Z^*$ in the error term, generating omitted variable bias in estimating  $\alpha$. Including it accounts for part of this confounding, but if the measurement error $\nu=Z-Z^*$ is correlated with $X$, the proxy is endogenous and its inclusion introduces an additional bias, which we call included variable bias (IVB). Whether to include the proxy therefore depends on which of the two biases is larger.

Our first result is that the covariance $\mathrm{Cov}(\nu,X)$ determines which of two cases applies. If $\mathrm{Cov}(\nu,X)=0$ and the proxy is informative within each treatment cell, in the sense that its true-positive rate exceeds its false-positive rate, then including the proxy does not increase the absolute bias. The remaining bias has the same sign as the omitted variable bias and is smaller in absolute value whenever the omitted variable bias is nonzero. If $\mathrm{Cov}(\nu,X)\ne 0$, the bias from inclusion contains a second term, which we call contamination. This term can reverse the sign of the bias and make its absolute value exceed that of the omitted variable bias.

Our second result is a test of $H_0:\mathrm{Cov}(\nu,X)=0$ against $H_1:\mathrm{Cov}(\nu,X)\ne 0$ that does not require validation data. For binary $X$, $\mathrm{Cov}(\nu,X)$ equals $\mathbb{P}(X=1)\mathbb{P}(X=0)$ times the difference between treated and untreated units in the proxy's average error. With three proxies independent given the confounder and the treatment, the eigendecomposition of \citet{hu2008}, applied within each treatment cell, identifies each proxy's error rates and hence this difference. We prove that the plug-in estimator is asymptotically normal and use this result to construct a Wald test of $H_0$ and a rule for choosing among several proxies. In simulations the test has close to nominal size and high power, and the selection rule performs well in modest samples.

This paper complements existing literature. As far as we are aware, this paper is the first to characterize Included Variable Bias formally in econometric terms. 
The term appears in the disparate-impact literature \citep{ayres2005,ayres2010,jung2024,soutomaior2026}, where it refers to bias from controlling for variables that are themselves tied to the group characteristic under study.  The statistics and econometrics literature, while not calling it such, have studied phenomena related to included variable bias.
\citet{battaglia2024} and \citet{ludwig2025} study inference when machine-learning outputs enter regressions. \citet{steinerKim2016} show, in a linear model with one observed and one unobserved confounder, that adjusting for the observed covariate can increase bias when the two confounders are correlated. \citet{bollingerMinier2015} show that including all available proxies minimizes bias under their assumptions, in which proxy errors are not correlated with treatment in the sense considered here. Our contribution is a test for included variable bias in such settings.

Section 2 characterizes included variable bias. Section 3 develops identification and estimation for a diagnostic test, with Monte Carlo evidence in Section 3.3. Section 4 concludes.

\section{Included Variable Bias: Characterization and Conditions}\label{sec:bias}

Let $A_k\in\{0,1\}$ be a candidate proxy for $Z^*$; we assume several proxies are available, $k=1,\ldots, K$ with $K\geq 3$.  The proxy $Z$ in the introduction is any one of these candidates. Proxy $k$'s measurement error  is $\nu_k=A_k-Z^*$. We furthermore assume the linear regression specification \eqref{eq:model}, finite second moments, 
\begin{equation}\label{eq:exog}
\Cov(\varepsilon,X)=\Cov(\varepsilon,A_k)=0,
\end{equation}
and no perfect collinearity between $X$ and $A_k$. The treatment is binary with $q=\Prb(X=1)\in(0,1)$. For $x\in\{0,1\}$ denote
\[
p_x=\Prb(Z^*=1\mid X=x)\in(0,1),\quad
f_{kx}=\Prb(A_k=1\mid Z^*=0,X=x),\quad
g_{kx}=\Prb(A_k=0\mid Z^*=1,X=x).
\]
Here $p_x$ is the prevalence of the confounder, $f_{kx}$ is the proxy's \emph{false-positive rate}, and $g_{kx}$ is its \emph{false-negative rate} in treatment cell $x$. We call the proxy \emph{informative} if $1-g_{kx}>f_{kx}$ for $x=0,1$.
Define
\[
C\equiv \Cov(X,Z^*),\quad d_k\equiv \Cov(X,\nu_k),\quad R_k\equiv\Cov(A_k,Z^*),\quad
V_X\equiv\Var(X),\quad V_{A_k}\equiv\Var(A_k),
\]
and $D_k\equiv V_XV_{A_k}-(C+d_k)^2>0$, which is positive because $X$ and $A_k$ are not collinear. Let $\alpha_{A_k}$ be the population coefficient on $X$ in a regression of $Y$ on $X$ and $A_k$, with an intercept, and let $\alpha_{\mathrm{short}}$ be the coefficient when $A_k$ is left out.

\begin{proposition}[Bias with and without the proxy]\label{prop:bias}
Under \eqref{eq:model}--\eqref{eq:exog},
\begin{align}
\alpha_{\mathrm{short}}-\alpha&=\gamma C/V_X,\label{eq:ovb}\\
\alpha_{A_k}-\alpha
&=\gamma\frac{CV_{A_k}-(C+d_k)R_k}{D_k} \label{eq:bias1}\\
&=\underbrace{\gamma\frac{C\Cov(A_k,\nu_k)}{D_k}}_{\text{residual confounding}}
\;\underbrace{-\;\gamma\frac{d_kR_k}{D_k}}_{\text{contamination}}.\label{eq:bias2}
\end{align}
\end{proposition}

\begin{proof}
The one-regressor formula and $\Cov(Y,X)=\alpha V_X+\gamma C$ give \eqref{eq:ovb}. The two-regressor population OLS formula gives
\[
\alpha_{A_k}=\frac{\Cov(Y,X)V_{A_k}-\Cov(Y,A_k)\Cov(X,A_k)}{D_k}.
\]
Substitute $\Cov(X,A_k)=C+d_k$, $\Cov(Y,X)=\alpha V_X+\gamma C$, and $\Cov(Y,A_k)=\alpha(C+d_k)+\gamma R_k$. The terms in $\alpha$ sum to $\alpha D_k$, which gives \eqref{eq:bias1}. Since $\Cov(A_k,\nu_k)=V_{A_k}-R_k$, the numerator of \eqref{eq:bias1} equals $C\Cov(A_k,\nu_k)-d_kR_k$, which gives \eqref{eq:bias2}.
\end{proof}

The contamination term is proportional to $d_k$ and therefore arises only when the proxy's error is correlated with $X$. We refer to the contamination term as the \emph{included variable bias} (IVB) of proxy $k$. It is distinct from the total bias from inclusion, $\alpha_{A_k}-\alpha$, which also contains the residual confounding term.

\begin{corollary}[Two regimes]\label{cor:regimes}
Maintain the conditions of Proposition \ref{prop:bias}.
\begin{enumerate}[label=(\alph*)]
\item If $\Cov(\nu_k,X)=0$ and the proxy is informative, then the contamination term is zero and
\[
\alpha_{A_k}-\alpha=\lambda_k(\alpha_{\mathrm{short}}-\alpha)
\quad\text{with}\quad 0\le\lambda_k<1.
\]
Including the proxy reduces the absolute bias whenever $\gamma C\ne0$ and does not change its sign.
\item If $\Cov(\nu_k,X)\ne0$, $R_k\ne0$, and $\gamma\ne0$, the contamination term is not zero. The bias from inclusion can then have the opposite sign to the omitted variable bias and a larger absolute value, even when the proxy is informative. 
\end{enumerate}
\end{corollary}

\begin{proof}
The biases vary with $d_k$ and with $r_k:=\Cov(A_k,Z^*)/\Var(A_k)=R_k/V_{A_k}$, the slope in a regression of $Z^*$ on $A_k$. Since $R_k=r_kV_{A_k}$, the numerator of \eqref{eq:bias1} equals $V_{A_k}\{C-r_k(C+d_k)\}$, so
\[
\alpha_{A_k}-\alpha=\gamma\frac{V_{A_k}\{C-r_k(C+d_k)\}}{D_k}.
\]

(a) If $d_k=0$, the contamination term is zero and $D_k=V_XV_{A_k}-C^2$. The display above and \eqref{eq:ovb} then give $\alpha_{A_k}-\alpha=\lambda_k(\alpha_{\mathrm{short}}-\alpha)$ with
\[
\lambda_k=\frac{V_XV_{A_k}(1-r_k)}{V_XV_{A_k}-C^2}.
\]
To bound $r_k$, let $b=\Prb(A_k=1,Z^*=0)$ and $c=\Prb(A_k=0,Z^*=1)$. Since $\E[A_k\nu_k]=b$ and $\E[\nu_k]=b-c$,
\[
\Cov(A_k,\nu_k)=b-\Prb(A_k=1)(b-c)=b\Prb(A_k=0)+c\Prb(A_k=1)\ge0.
\]
Because $\Cov(A_k,\nu_k)=V_{A_k}-R_k=V_{A_k}(1-r_k)$, we have $r_k\le1$, so $\lambda_k\ge0$. Next, since $V_{A_k}r_k=R_k$, $\lambda_k<1$ if and only if $V_XR_k>C^2$. To prove this inequality, use the law of total covariance:
\[
R_k=\E\{\Cov(A_k,Z^*\mid X)\}+\Cov(\E[A_k\mid X],\E[Z^*\mid X]).
\]
For binary $X$, $\E[A_k\mid X]$ and $\E[Z^*\mid X]$ are linear in $X$ with slopes $\Cov(A_k,X)/V_X$ and $C/V_X$. The condition $d_k=0$ means $\Cov(A_k,X)=C$, so the second term equals $C^2/V_X$. Within cell $x$,
\[
\Cov(A_k,Z^*\mid X=x)=p_x(1-g_{kx})-p_x\{p_x(1-g_{kx})+(1-p_x)f_{kx}\}=p_x(1-p_x)(1-g_{kx}-f_{kx}),
\]
which is positive for an informative proxy because $0<p_x<1$, so the first term is positive. Hence $R_k>C^2/V_X$ and $\lambda_k<1$. The bias claims follow from $0\le\lambda_k<1$ and \eqref{eq:ovb}.

(b) The contamination term $-\gamma d_kR_k/D_k$ is a product of nonzero factors. To see when it dominates, suppose $C>0$, $r_k>0$, and $\gamma\ne0$. Dividing the display above by \eqref{eq:ovb} gives
\[
\frac{\alpha_{A_k}-\alpha}{\alpha_{\mathrm{short}}-\alpha}=\frac{V_XV_{A_k}\{C-r_k(C+d_k)\}}{C\,D_k}.
\]
Since $V_X$, $V_{A_k}$, $C$, and $D_k$ are positive, the ratio is negative if and only if $r_k(C+d_k)>C$. Hence the bias from inclusion has the opposite sign to the omitted variable bias if and only if
\[
d_k>C\,\frac{1-r_k}{r_k},
\]
and it exceeds the omitted variable bias in absolute value if and only if $V_XV_{A_k}\,|C-r_k(C+d_k)|>C\,D_k$. 
\end{proof}

\paragraph{Example.} Here we illustrate an informative proxy with $d_k\ne0$ for which the bias from inclusion has the opposite sign to the omitted variable bias and a larger absolute value. Consider $Y=2X+3Z^*+\varepsilon$ with $
X\sim\operatorname{Bernoulli}(.5)$, $
\Prb(Z^*=1\mid X=0)=.4$, and 
$\Prb(Z^*=1\mid X=1)=.6.$
Then $C=.05$, $V_X=.25$, and the omitted variable bias is $.6$. We compare two proxies $Z$ for the same $Z^*$, which differ in whether $Cov(\nu, X)=0$. Table \ref{tab:paired-example} reports their error rates and the population results.

\begin{table}[h!]
\centering
\caption{Comparing Omitted vs. Included Variable Bias, for two proxies}\label{tab:paired-example}
\small
\begin{tabular}{lccccc}
\toprule
& $(f_0,g_0)$ & $(f_1,g_1)$
& $\E[\nu\mid X=0]$ & $\E[\nu\mid X=1]$ & $\Cov(\nu,X)$ \\
\midrule
Proxy I: orthogonal error & $(.10,.15)$ & $(.15,.10)$ & $.000$ & $.000$ & $.000$ \\
Proxy II: error correlated with $X$ & $(.01,.90)$ & $(.90,.01)$ & $-.354$ & $.354$ & $.177$ \\
\bottomrule
\end{tabular}

\vspace{.35em}
\begin{tabular}{lccccc}
\toprule
& Coefficient in & Inclusion & Residual & & Omission \\
& Long-regression & bias & confounding & Contamination & bias \\
\midrule
True value & 2.0000 &&&&\\
Proxy I & $2.1500$ & $+.1500$ & $+.1500$ & $.0000$ & $+.6000$ \\
Proxy II & $1.2592$ & $-.7408$ & $+2.5021$ & $-3.2428$ & $+.6000$ \\
\bottomrule
\end{tabular}
\end{table}

Proxy I is informative and its error has mean zero in both treatment cells, so the contamination term is zero and Corollary \ref{cor:regimes}(a) applies.

Proxy II is informative, but its mean error is positive among treated units and negative among untreated units. Its covariance with $X$ is therefore large, so $D$ falls from $.060$ to $.011$ and both terms increase in magnitude. The contamination term exceeds the residual confounding term in absolute value, and the inclusion bias, $-.74$, has the opposite sign to the omitted variable bias and exceeds it in absolute value.

\section{Diagnostic Testing for Included Variable Bias}\label{sec:hyp}

Given the above, we next propose, for each candidate proxy, a test of
\begin{equation}\label{eq:hyp}
H_0:\Cov(\nu_k,X)=0\qquad\text{against}\qquad H_1:\Cov(\nu_k,X)\ne0.
\end{equation}
For binary $X$ the hypothesis reduces to a comparison of mean errors across treatment cells. Let
\begin{equation}\label{eq:m}
m_{kx}=\E[\nu_k\mid X=x]=(1-p_x)f_{kx}-p_xg_{kx},
\qquad
\Delta_k=m_{k1}-m_{k0}.
\end{equation}

\begin{lemma}\label{lem:moment}
For binary $X$,
\begin{equation}\label{eq:d-delta}
d_k=\Cov(\nu_k,X)=q(1-q)\Delta_k.
\end{equation}
Hence $H_0$ holds if and only if $\Delta_k=0$.
\end{lemma}

\begin{proof}
Given $X=x$, $\nu_k=1$ with probability $(1-p_x)f_{kx}$, $\nu_k=-1$ with probability $p_xg_{kx}$, and $\nu_k=0$ otherwise. This proves the formula for $m_{kx}$. Also $\E[X\nu_k]=qm_{k1}$ and $\E[\nu_k]=(1-q)m_{k0}+qm_{k1}$, so $\Cov(\nu_k,X)=qm_{k1}-q\{(1-q)m_{k0}+qm_{k1}\}=q(1-q)(m_{k1}-m_{k0})$. Since $0<q<1$, the last claim follows.
\end{proof}

 When $\Delta_k\ne0$, the mean error of the proxy differs between treated and untreated units, so the proxy covaries with $X$ beyond what its dependence on $Z^*$ implies. Conditioning on the proxy then removes variation in $X$ that identifies $\alpha$, driving the contamination term which leads to IVB. By Lemma \ref{lem:moment}, the contamination term is
\[
-\gamma\frac{d_kR_k}{D_k}=-\gamma\frac{q(1-q)\Delta_kR_k}{D_k},
\]
which, when $R_k\ne0$, is zero if and only if $H_0$ holds. Note that $H_0$ restricts the mean error of the proxy, not whether its error rates vary with $x$. If $f_{kx}=f_k$ and $g_{kx}=g_k$ for $x=0,1$, then \eqref{eq:m} gives $\Delta_k=-(f_k+g_k)(p_1-p_0)$, which is nonzero whenever the prevalence of $Z^*$ differs across cells and the proxy makes errors. Conversely, error rates can vary with $x$ and still give $\Delta_k=0$; the simulation results in Section 4 will consider these cases.

\subsection{Identification without validation data}\label{sec:id}

The quantities $\Delta_k$ in the above formula are not directly observed.  One possibility is to use validation data, which would directly identify the moments in $\Delta_k$.  However, such data may not be readily available or may not exist when there is no ground truth for $Z^*$.   Here we demonstrate that they can be recovered without validation data.

Suppose we observe three binary measurements $A_a,A_b,A_c$ for each unit. We maintain the following assumptions, in addition to the conditions of Section \ref{sec:bias}.

\begin{assumption}[Sampling]\label{as:iid}
The observations $(X,A_a,A_b,A_c)$ are i.i.d., with $q\in(0,1)$ and $p_x\in(0,1)$ for $x=0,1$.
\end{assumption}

\begin{assumption}[Conditional independence]\label{as:ci}
In each treatment cell the three measurements are mutually independent given the confounder:
\begin{equation}\label{eq:ci}
\Prb(A_a,A_b,A_c\mid Z^*,X=x)
=\prod_{k\in\{a,b,c\}}\Prb(A_k\mid Z^*,X=x),\qquad x=0,1.
\end{equation}
\end{assumption}

\begin{assumption}[Rank]\label{as:rank}
$1-g_{kx}\ne f_{kx}$ for $k\in\{b,c\}$ and $x=0,1$.
\end{assumption}

\begin{assumption}[Informative anchor]\label{as:anchor}
Proxy $A_a$, which we call the anchor, is informative: $1-g_{ax}>f_{ax}$ for $x=0,1$.
\end{assumption}

Assumption \ref{as:ci} allows the error rates of each proxy to depend on $X$, which is the source of included variable bias. Assumption \ref{as:rank} makes the matrices $L^{(x)}$ and $L_c^{(x)}$ defined below, and hence $G^{(x)}_{A_b,A_c}$, nonsingular. Assumption \ref{as:anchor} makes the relevant eigenvalues distinct, assigns the larger eigenvalue to $Z^*=1$, and ensures that the latent labels have the same meaning in both cells.

For each $x$, form the observed matrices
\begin{align*}
G^{(x)}_{A_a=1,A_b,A_c}
&=\left[\Prb(A_a=1,A_b=i,A_c=j\mid X=x)\right]_{i,j=0}^1,\\
G^{(x)}_{A_b,A_c}
&=\left[\Prb(A_b=i,A_c=j\mid X=x)\right]_{i,j=0}^1.
\end{align*}
Following \citet{hu2008}, condition \eqref{eq:ci} implies
\begin{equation}\label{eq:eigen}
M^{(x)}=G^{(x)}_{A_a=1,A_b,A_c}
\{G^{(x)}_{A_b,A_c}\}^{-1}
=L^{(x)}D_a^{(x)}\{L^{(x)}\}^{-1}.
\end{equation}
Column $z$ of $L^{(x)}$ is the distribution of $A_b$ given $Z^*=z$ and $X=x$, and diagonal element $z$ of $D_a^{(x)}$ is $\Prb(A_a=1\mid Z^*=z,X=x)$.

\begin{proposition}[Identification of the tested moment]\label{prop:id}
Under Assumptions \ref{as:iid}--\ref{as:anchor}, the distribution of $(A_a,A_b,A_c,X)$ identifies $p_x$, $f_{kx}$, and $g_{kx}$ for every proxy and treatment cell. It therefore identifies $m_{kx}$, $\Delta_k$, and $d_k=q(1-q)\Delta_k$.
\end{proposition}

\begin{proof}
Fix $x$. By \eqref{eq:ci}, $G^{(x)}_{A_b,A_c}=L^{(x)}\Pi^{(x)}\{L_c^{(x)}\}'$ and $G^{(x)}_{A_a=1,A_b,A_c}=L^{(x)}D_a^{(x)}\Pi^{(x)}\{L_c^{(x)}\}'$, where $\Pi^{(x)}=\operatorname{diag}(1-p_x,p_x)$ and column $z$ of $L_c^{(x)}$ is the distribution of $A_c$ given $Z^*=z$ and $X=x$. Nonsingularity (Assumption \ref{as:rank}) gives \eqref{eq:eigen}. By the discrete eigendecomposition result of \citet{hu2008}, distinct eigenvalues, which Assumption \ref{as:anchor} guarantees, identify the diagonal of $D_a^{(x)}$ and the columns of $L^{(x)}$, each normalized to sum to one, up to a common permutation. Informativeness of $A_a$ fixes the permutation in each cell, so the label $Z^*=1$ refers to the same latent state for $x=0$ and $x=1$. The marginal law of $A_b$ equals $L^{(x)}(1-p_x,p_x)'$, which identifies $p_x$. Then $L_c^{(x)}=[\{L^{(x)}\Pi^{(x)}\}^{-1}G^{(x)}_{A_b,A_c}]'$. The eigenvalues already give both response probabilities of $A_a$. Hence all three confusion matrices, and so all $f_{kx}$ and $g_{kx}$, are identified. Equation \eqref{eq:m} maps them to $m_{kx}$ and $\Delta_k$. 
\end{proof}

The informativeness of each proxy can therefore be assessed from the estimated error rates.

\subsection{Estimation and inference}\label{sec:inference}

Estimate each within-$X$ joint law of $(A_a,A_b,A_c)$ by its eight cell frequencies. Apply \eqref{eq:eigen} with the same anchor rule in both cells, and plug the recovered $\widehat p_x,\widehat f_{kx},\widehat g_{kx}$ into
\[
\widehat m_{kx}=(1-\widehat p_x)\widehat f_{kx}
-\widehat p_x\widehat g_{kx},
\qquad
\widehat\Delta_k=\widehat m_{k1}-\widehat m_{k0}.
\]

Let $\theta$ collect the probabilities of the sixteen cells of $(X,A_a,A_b,A_c)$, and $\widehat\theta$ their sample frequencies. Let $h_k(\theta)$ be the map that conditions on $X$, performs the two eigendecompositions with the fixed ordering, and returns $\Delta_k$, so $\widehat\Delta_k=h_k(\widehat\theta)$. Let $J_k=\partial h_k(\theta)/\partial\theta'$ and $\Sigma=\operatorname{diag}(\theta)-\theta\theta'$.

\begin{theorem}[Asymptotic normality]\label{thm:inference}
Suppose Assumptions \ref{as:iid}--\ref{as:anchor} hold. Then
\begin{equation}\label{eq:clt}
\sqrt n(\widehat\Delta_k-\Delta_k)
\ \Rightarrow\ N(0,J_k\Sigma J_k').
\end{equation}
\end{theorem}

\begin{proof}
The map $h_k$ composes conditioning on $X$, a $2\times2$ matrix inversion, the decomposition of a matrix with simple eigenvalues, whose anchor ordering is constant near $\theta$, and rational maps. Under the stated conditions each step is differentiable at $\theta$. The multinomial central limit theorem, $\sqrt n(\widehat\theta-\theta)\Rightarrow N(0,\Sigma)$, and the delta method give \eqref{eq:clt}; see \citet{vanderVaart1998}.
\end{proof}

Using the asymptotic result above, we construct test statistics for the hypothesis of interest.  Under $H_0$, the Wald test statistic $T_k=\widehat\Delta_k/\widehat{\operatorname{se}}(\widehat\Delta_k)$ with %
$\widehat{\operatorname{se}}(\widehat\Delta_k)=\{J_k(\widehat\theta)\Sigma(\widehat\theta)J_k(\widehat\theta)'/n\}^{1/2}$
converges to $N(0,1)$ for each candidate proxy $k$.  Hence, among the set of candidate proxies $A_k,\ k=1,\ldots,K$, a proxy for which $H_0$ is not rejected has an IVB that we cannot distinguish from zero, and if $H_0$ holds and the proxy is informative, including it does not increase the absolute bias (Corollary \ref{cor:regimes}(a)). Because $\widehat\Delta_k$ is consistent (Theorem \ref{thm:inference}), ranking the candidates by $|\widehat\Delta_k|$ selects the proxy with zero IVB with probability approaching one when exactly one candidate satisfies $H_0$. This is illustrated in the simulation results next. 

\subsection{Monte Carlo evidence}\label{sec:mc}

The simulation design sets $q=.5$, $p_0=.25$, and $p_1=.75$. Given $(Z^*,X)$, the three proxies are independent, and all are informative in both $X=1$ and $X=0$ cells. Proxy $a$ has  $(f,g)=(.10,.10)$ invariant to $X$, which give $\Delta_a=-.10$. Proxy $b$ has $(f_0,g_0)=(.10,.06)$ and $(f_1,g_1)=(.36,.04)$; its error rates vary with $x$, but $m_{b0}=m_{b1}=.06$, so $\Delta_b=0$. Proxy $c$ has $(f_0,g_0)=(.05,.30)$ and $(f_1,g_1)=(.52,.03)$, which give $\Delta_c=.145$.   Thus proxy $b$ leads to the smallest IVB.

We run 1,000 replications at $n=2{,}000$ and $n=10{,}000$. Standard errors use a numerical plug-in Jacobian and the multinomial covariance. ``Reject'' is the rejection rate of $H_0$ at the 5 percent level. We select the proxy which has the smallest value of $|\widehat\Delta_k|$ in the sample, and ``Select winner'' column reports the share of samples in which the selection rule selects proxy $b$.

\begin{table}[!hbtp]
\centering
\caption{Finite-sample performance of the test}\label{tab:mc}
\resizebox{\textwidth}{!}{\input{tables/ivb_monte_carlo.tex}}
\begin{minipage}{\textwidth}\footnotesize
\emph{Notes:} Bias and SD are the mean error and empirical standard deviation of $\widehat\Delta_k$. $\overline{\mathrm{SE}}/\mathrm{SD}$ is the mean estimated standard error divided by SD. Cover is the coverage of the pointwise 95 percent interval. Fail is the share of draws in which identification or standard-error computation fails. Selection rates appear once per sample size.
\end{minipage}
\end{table}

The test has close to nominal size and high power in our simulations, and the delta-method intervals have close to nominal coverage. In Table \ref{tab:mc}, the bias of $\widehat\Delta_k$ is at most $.002$, standard-error ratios are near one, size is $3.8$ to $4.1$ percent, and power is at least $93$ percent. The selection rule correctly picks proxy $b$ in $96.1$ percent of samples at $n=2{,}000$ and in every sample at $n=10{,}000$.

\section{Conclusion}\label{sec:conclusion}

This paper studies the bias of the treatment coefficient when a binary proxy for an unobserved confounder is included as a control. The covariance between the proxy's error and the treatment determines whether including the proxy can yield a larger absolute bias than omitting it. When $\Cov(\nu,X)=0$ and the proxy is informative, the bias from inclusion has the same sign as the omitted variable bias and a smaller absolute value whenever the omitted variable bias is nonzero. When $\Cov(\nu,X)\ne0$, the bias from inclusion contains a contamination term, which can give it the opposite sign and a larger absolute value. For binary $X$, the covariance equals a scaled difference in mean errors across treatment cells. With three proxies it is identified without validation data, and simulations demonstrate the good performance of our diagnostic test in moderately sized samples.

\linespread{1}\small
\bibliographystyle{apalike}
\bibliography{IVB_paper}

\end{document}

%% file: tables/ivb_monte_carlo.tex
\begin{tabular}{r l r r r r r r r r}
\toprule
$n$ & Proxy & $\Delta_k$ & Bias & SD & $\overline{\mathrm{SE}}/\mathrm{SD}$ & Cover & Reject & Fail & Select winner \\
\midrule
2,000 & a & -0.100 & 0.002 & 0.026 & 1.023 & 0.958 & 0.932 & 0.004 & -- \\
2,000 & b & 0.000 & 0.001 & 0.027 & 1.005 & 0.962 & 0.038 & 0.004 & 0.961 \\
2,000 & c & 0.145 & 0.002 & 0.027 & 1.032 & 0.960 & 1.000 & 0.004 & -- \\
\addlinespace
10,000 & a & -0.100 & 0.000 & 0.012 & 1.016 & 0.953 & 1.000 & 0.000 & -- \\
10,000 & b & 0.000 & 0.001 & 0.012 & 1.022 & 0.959 & 0.041 & 0.000 & 1.000 \\
10,000 & c & 0.145 & 0.001 & 0.012 & 1.027 & 0.961 & 1.000 & 0.000 & -- \\
\bottomrule
\end{tabular}